\documentclass[runningheads]{llncs}
\usepackage[T1]{fontenc}
\usepackage{newtxtext}
\usepackage[varvw]{newtxmath}
\usepackage{graphicx}
\usepackage{xcolor}
\usepackage[hidelinks]{hyperref}
\hypersetup{pdftitle={Authorized Yet Leaky: Inferring Private Activity from Task Handoffs},pdfauthor={Zhuotao Lian, Qingkui Zeng, Chunhua Su}}

\usepackage{booktabs}
\newcommand{\code}[1]{\texttt{#1}}

\newcommand{\cat}{\mathbin{\Vert}}
\begin{document}
\title{Authorized Yet Leaky:\texorpdfstring{\\}{ }Inferring Private Activity from Task Handoffs}
\titlerunning{Inferring Private Activity from Task Handoffs}

\author{Zhuotao Lian\inst{1} \and
Qingkui Zeng\inst{2} \and
Chunhua Su\inst{3}\thanks{Corresponding author}}
\authorrunning{Z. Lian et al.}

\institute{Graduate School of Advanced Science and Engineering, Hiroshima University, Higashi-Hiroshima, Japan \and
School of Artificial Intelligence, Tongling University, Tongling, Anhui, China \and
School of Computer Science and Engineering, University of Aizu, Aizuwakamatsu, Japan\\
\email{chsu@u-aizu.ac.jp}
}
\maketitle

\begin{abstract}
A security team often keeps its exchanges with vendors confidential until it publishes an advisory. We show that a contractor who receives only authorized public bulletins can still learn that a vendor has replied about an unpublished case. The leak arises when a service selects the newest records from a shared queue and then removes the private ones. A reply takes a slot and shortens the list, while the new assignments stay the same. In a local replay of twenty years of CERT/CC dates, the task log was the same with and without the replies on 946 days. A shorter list revealed a reply on 418 of these days (44\%), with no false detections. On 197 days it did so before any recorded public signal for the cases involved, by a median of 13 days. Among the 130 reply days that preceded public signals and passed a full year of task audits, lists exposed 53\%. Sending lists only with new tasks still exposed 87\% of the intervals that daily lists exposed. We derive the exact minimum number of private arrivals that a sequence of lists proves under a token budget. On 2,294 software issues, counting over four weeks proves 2.85 times as many arrivals as counting week by week. Finally, we give a necessary and sufficient condition for sending only new records without changing any assignment. At our main budget, limiting before filtering lost 5\% of assignments over 28 days and 21\% over 90 days, while our rule lost none.

\keywords{Access Control \and Information Leakage \and Task Handoffs \and Activity Inference \and Noninterference}
\end{abstract}

\section{Introduction}
\label{sec:introduction}

A contractor prepares a daily digest of public security bulletins. Yesterday the contractor received four bulletins. Today the security desk published one new bulletin, yet the contractor received only three. Where did the fourth one go?

The answer depends on how the desk prepares the list. Suppose it keeps public bulletins and confidential vendor replies in the same queue. Each evening it takes the four newest records, removes any replies, and sends the rest to the contractor. A new bulletin can replace an old bulletin, but it cannot shorten the list. If the desk keeps old records and indexes replies the day they arrive, the shorter list tells the contractor that a vendor replied today.

\begin{figure}[t]
\centering
\includegraphics[width=\linewidth]{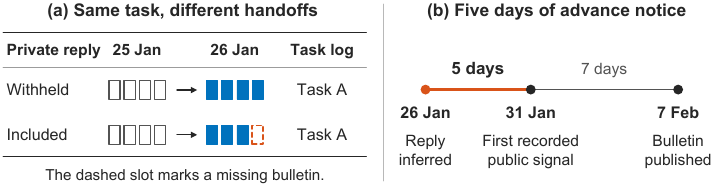}
\Description{Both versions of the 26 January handoff assign the same new bulletin. Including a private reply reduces the list from four bulletins to three. The first recorded public signal follows five days later.}
\caption{A day in our replay of CERT/CC records. The contractor receives the same new task, A, in both runs. The shorter list reveals the reply five days before the first recorded public signal.}
\label{fig:motivating}
\end{figure}

Security teams coordinate with vendors before publishing advisories~\cite{coord}, and the desk may want to keep this exchange private until it can alert affected users. If the queue accepts replies only for cases awaiting publication, the gap reveals work on such a case.

A routine audit misses the disclosure, as Fig.~\ref{fig:motivating} shows. The contractor's software discards bulletins it has seen and creates one task for each new bulletin. With or without the reply, it logs just one task, and every delivered record passes its access check.

B\"uttcher and Clarke~\cite{buettcher} showed that filtering search results after retrieval can reveal information about inaccessible files. Wang et al.~\cite{wang} showed how shared ranking statistics can disclose other tenants' terms and document counts. We show that ordering by time alone can tell a worker when a private record arrived.

An auditor can replay a day without private replies and compare the two runs. The worker sees only one run. To learn of a reply, it must rule out every other explanation for the gap, such as a smaller page or an unusually long bulletin. We therefore ask whether a day without a reply could explain the assignments and notifications, then whether it could explain the list.

We make three contributions.
\begin{itemize}
\item We show that matching task logs can hide a disclosure. In a local replay of CERT/CC dates, lists revealed private replies on 418 of 946 days with identical task logs, 197 of them ahead of public signals by a median of 13 days. The leak persists after a year of matching audits, with fewer deliveries and, in a separate issue replay, with signed notifications held fixed (Sections~\ref{sec:disclosure} and~\ref{sec:service}).
\item We determine the exact minimum number of private arrivals that a sequence of lists proves under a token budget. At a fixed page limit, we prove that comparing two lists at a time detects all provable activity and gives the exact count for up to four intervals. Counting over four weeks proves 2.85 times as many arrivals as counting by week (Sections~\ref{sec:audit} and~\ref{sec:measure}).
\item We give a necessary and sufficient condition for sending only new records while assigning exactly the same tasks in order. At our main budget, limiting before filtering lost 5\% of assignments over 28 days and 21\% over 90 days, while this rule lost none (Section~\ref{sec:analysis}).
\end{itemize}

\section{System and Threat Model}
\label{sec:contract}

Our observer is the worker that receives the list before duplicates are removed. It may be a person or a program acting for a contractor. It may read every record it receives, but it is not entitled to know about private activity.

\subsection{Who receives the original list?}

The public n8n workflow template 18860 checks ServiceNow every 15 minutes~\cite{slatemplate}. To estimate how long an incident may take, it requests the 20 most recent resolutions with the same category and priority. ServiceNow documents that the limit applies before access checks~\cite{snowtable}, and the connector does not refill the page~\cite{slacode}. Records that the account cannot read can therefore shorten the page.

We ran the released connector and the alert logic locally in n8n on synthetic ServiceNow responses. In all 13 tests the connector requested one page of 20 and the calculation received every returned row. Histories of 1, 4, 19 and 20 rows with the same mean duration produced identical Slack text whenever an alert fired. The component thus sees the row count, while a reader of the alert does not.

A separate ServiceNow monitoring bot checks each page against its log of processed tickets~\cite{snowbot}. It too receives the list before deduplication. The disclosure matters whenever the party in control of such a component is not entitled to know about private activity.

\subsection{Two ways to build the same worker's list}

A trusted gateway answers a fixed query at each scheduled read, or poll. It starts with an empty index. Records have unique IDs, fixed contents and positive integer costs. We call a record an arrival when it enters the index. Records remain in the index, newest first by arrival, except where we specify a different ordering. The worker can read some records under a fixed grant $A$. We call the rest private.

Let $X_t$ be the ordered index at poll $t$. The gateway can keep the records the worker may read ($P_A$), take the first $k$ records ($L_k$), or stop at the first record that would take the total cost over budget $B$ ($T_B$). The policies differ in when they apply the limit. Read the formulas from right to left.
\begin{align}
 E_t &= T_B P_A L_k X_t && \text{limit the shared page, then filter}, \label{eq:e}\\
 Q_t &= T_B L_k P_A X_t && \text{filter first, then limit the page}. \label{eq:q}
\end{align}
Policy $E$ leaves the slots that private records occupied empty. Policy $Q$ fills the page from the worker's own records. Both preserve order and stop at the same budget, so $E_t$ is a prefix of $Q_t$.

\begin{figure}[!htb]
\centering
\includegraphics[width=\linewidth]{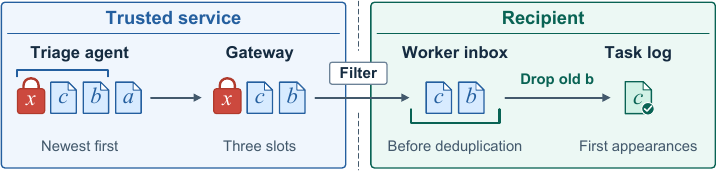}
\Description{The gateway selects x, c, b and removes the private reply x. The worker receives c and b. It has already processed b, so only c enters the log.}
\caption{A three-slot handoff under $E$. The worker receives two bulletins, $c$ and $b$, before discarding $b$ as a duplicate. An auditor sees only the new task $c$.}
\label{fig:handoff-boundary}
\end{figure}

\subsection{What can the worker conclude?}

Suppose the desk now sends a weekly list with three slots and ample budget. In week one it publishes $a$ followed by $b$. In week two it publishes $c$. The worker receives $[b,a]$ and then $[c,b]$. With no private replies it would have received $[c,b,a]$ the second week.

A reply after $c$ explains the missing $a$ (Fig.~\ref{fig:handoff-boundary}). A reply between $a$ and $b$ in week one also explains it. That reply would have fit beside both bulletins in week one, then pushed $a$ off the page when $c$ arrived. The worker can be certain of a reply over the two weeks without being certain of a reply in either week separately.

At scheduled polls the worker sees $\mathcal T_t=(Y_1,\ldots,Y_t)$, including empty lists, and any specified notifications. In Section~\ref{sec:trigger} it sees only delivered lists. It cannot inspect the shared page, change the query or insert records. Its inference uses neither timing nor model state. When several private projects share the queue, the inference generally concerns their combined activity.

Let $\mathcal H(\mathcal T_t)$ contain all histories consistent with these observations. Write $N_H(i,j)$ for the number of private arrivals in history $H$ after poll $i$ and through poll $j$. The number of private arrivals the worker can guarantee is
\begin{equation}
 \underline N(i,j\mid\mathcal T_t)=\min_{H\in\mathcal H(\mathcal T_t)}N_H(i,j),
 \qquad 0\le i<j\le t.
 \label{eq:interval-minimum}
\end{equation}
A positive minimum means every explanation requires private activity. A zero means inactivity remains possible~\cite{opacity}. After the second poll in our example, both weekly minima are zero. The two-week minimum is one.

\subsection{What should a handoff protect?}

Checking each record establishes that the worker may read it. Activity confidentiality asks for more. With the same public parameters and page widths, two histories that agree on everything the worker may read must produce the same lists~\cite{ifc}.
\[
 (\forall s\le t,\ P_A X_s=P_A X'_s)\quad\Longrightarrow\quad\mathcal T_t=\mathcal T'_t.
\]
Policy $Q$ satisfies this condition by construction. Figure~\ref{fig:motivating} shows how $E$ can fail it.

Some workers need the full context $Q_t$. Others need only new tasks. Write $\mathcal I(Y)$ for the IDs in list $Y$. The task log records first appearances in order,
\[
 J_t(Y)=\bigl[\,x\in Y_t:\ \mathrm{id}(x)\notin\textstyle\bigcup_{s<t}\mathcal I(Y_s)\,\bigr].
\]
We call the assignments faithful if $J_t(Y)=J_t(Q)$ at every poll. In week two, both $[c,b,a]$ and $[c,b]$ yield just $[c]$. Checking the log alone thus misses the disclosure.

\section{How Early Can a Worker Learn of a Vendor Reply?}
\label{sec:disclosure}

On 26 January 2006 the list in our replay shrank from four bulletins to three. The shorter list proves to the worker that a vendor replied that day. The bulletin for the case appeared on 7 February, but CERT/CC dates public knowledge of the issue to 31 January. We therefore count five days of advance notice (Fig.~\ref{fig:motivating}). We first explain this conclusion, then measure how often it holds over twenty years.

\subsection{What a shorter list proves}

Suppose the budget can hold a full page. Old records stay in the index in the same relative order, and the worker keeps access to previously readable records. New records can enter at any position. The worker does not need the page limit itself. It needs only a bound on how far the limit could have fallen since the previous poll.

\begin{lemma}[Length decrease]\label{lem:drop}
Let $y$ and $e$ be the previous and current list lengths under $E$. If the page limit can fall by at most $\delta\geq0$ slots, at least $\max(0,y-e-\delta)$ records entered the index between polls and were private at the second poll. At constant width this is the best possible bound from the lengths alone.
\end{lemma}
\begin{proof}
First change the page limit and permissions on the old records. The worker loses at most $\delta$ entries. Now insert the new records in their final order. A readable record that enters the page replaces at most one readable record and adds one of its own. Only a private record can shorten the list, by at most one. With $h$ new private records we therefore have $e\ge y-\delta-h$.

For tightness, fix any positive width $k\ge\max(y,e)$. If $e<y$, fill the page with $k-y$ private records followed by $y$ readable ones. Insert $y-e$ private records at the front. They displace exactly $y-e$ readable records. If $e\ge y$, start with just $y$ readable records and add $e-y$ readable ones.
\end{proof}

The time a record enters the index can differ from the time someone creates it. If the delay is at most $D$, a drop of more than $\delta$ between reads at $s$ and $t$ implies at least $y-e-\delta$ creations in $(s-D,t]$. Our daily replay uses same-day indexing, and Appendix~\ref{app:checks} varies the delay.

\subsection{Replaying a security desk's daily work}

We built a local queue from the CERT/CC archive~\cite{certdata}. Each day the desk adds newly published bulletins. It adds a vendor reply on its response date only if the case still awaits a bulletin that evening. This rule uses the desk's own publication history.

Starting empty on 1 January 2000, the desk read the queue every evening through 2019. The archive supplied the dates of 3,498 bulletins and 2,468 qualifying replies about cases eventually published, and we set the routing, permissions and schedule. The worker knew that the desk kept four slots, retained old records and never trimmed the list for cost. Bulletin IDs and public date markers used separate gapless counters.

We ran $E$ and $Q$ with AuthZed's LangChain integration for SpiceDB~\cite{authzed}. A scripted worker in the OpenAI Agents SDK~\cite{handoff} recorded each list before deduplication. For each reply day we replayed $E$ without that day's replies, keeping earlier history and public inputs fixed. We then checked two things.
\begin{enumerate}
\item Did all three runs assign the same new tasks in the same order? If so, the task log was also consistent with no reply.
\item Did the actual list shrink since yesterday? If so, the worker could rule out that possibility by Lemma~\ref{lem:drop}.
\end{enumerate}
The archive records dates without an order within a day. We ran the history with replies ranked first each day and again with bulletins ranked first. A detection must pass both tests in both runs.

\subsection{How much advance notice did the lists give?}

\begin{figure}[t]
\centering
\includegraphics[width=\linewidth]{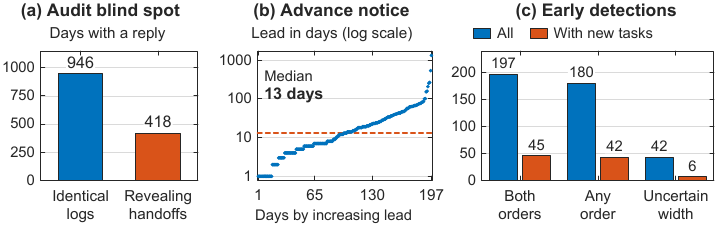}
\Description{Of 946 reply days with matching tasks, 418 had a shorter list. The 197 positive leads had a median of 13 days. Of those, 180 survive any order and 42 survive a possible one-slot decrease under both batch orders.}
\caption{What the task log missed. (a) The 418 days with revealing handoffs are a subset of the 946 days with identical assignments. (b) Each point is one day when the worker learned of a reply ahead of public reports. (c) Early detections that hold under both batch orders, under any order within a day, and when the page may also shrink by one slot without notice.}
\label{fig:signals}
\end{figure}

Vendors replied on 1,113 of 7,305 days. On 946 of those days the tasks matched, so the task log gave no sign of a reply. A shorter list nevertheless revealed one on 418 of the 946 days, or 44\% (Fig.~\ref{fig:signals}a). No list shrank on a day without a reply.

The evaluator knows which cases drew replies. To measure the lead conservatively, we used the earliest recorded public signal across all cases that drew a reply that day. For each case we took the earlier of its bulletin date and CERT/CC's estimate of first public knowledge, which can default to publication~\cite{certdate}. We also checked other notes sharing a CVE and National Vulnerability Database publication dates~\cite{nvdclock}.

On 197 of the 418 days, the worker learned of a reply before that signal. The median lead on these early days was 13 days (Fig.~\ref{fig:signals}b). On the other 221 days a public signal was already on record. Of the 197 early detections, 180 hold for any order within a day. If the page may also shrink by one slot, 42 remain under both batch orders (Fig.~\ref{fig:signals}c).

These replies all concern cases awaiting publication. In a broader queue that also admits replies about published cases, a shorter list shows that some vendor replied. This queue gave 407 detections, 104 early.

\subsection{Would a longer audit catch the disclosure?}

We repeated the audit over consecutive days ending on each reply date. Every day had to pass the task check in both runs, each time withholding just that day's replies. We kept the full queue and task history throughout.

With just the current day checked, 420 reply days passed the audit and preceded every associated public signal. The worker detected replies on 197 of them, or 47\%. After 365 consecutive days of agreement, 130 days remained eligible and the worker detected 69, or 53\%, with a median lead of 12 days. A longer audit therefore did not lower the detection rate. Table~\ref{tab:dates} gives the intermediate windows.

\subsection{What if the desk sends a list only with a new task?}
\label{sec:trigger}

On 120 of the 197 early days, the worker received neither a new task nor a public marker. A natural defense is to skip such quiet days and deliver $E_t$ only when $J_t(E)$ is nonempty. We tested it on the archived daily lists. A worker who last received a list on Friday and sees a shorter one on Monday can establish a reply since Friday, without knowing on which day it arrived.

We compared the two delivery rules on the same intervals, each running from one delivery to the next. The two runs produced 1,759 and 1,847 deliveries, with 1,692 intervals in common. We kept an interval if it met three conditions. First, at least one reply arrived in it. Second, all associated public signals came after the second delivery. Third, withholding its replies left the ordered tasks unchanged and equal to those of $Q$, both at the second delivery and on every day in between. This left 152 intervals.

We then applied the same length test to the lists each worker saw. Daily lists revealed a reply in 105 intervals, shrinking on the same day in both runs. The two endpoint lists alone still revealed 91 of these 105, with a median lead of 11 days from the second delivery. Of the 91 intervals, 18 lasted one day and 73 spanned several days. Skipping quiet days thus preserves 87\% of the detections.

\section{What Does a List Add to Signed Notifications?}
\label{sec:service}

A service may also send signed notifications, and a gap in these might itself reveal private activity. To isolate what the list adds, we held every message fixed and changed only when a private issue became searchable.

\subsection{Two schedules for the same messages}

We replayed 215 issue openings from GH Archive~\cite{gha} between 15:00 and 19:00 UTC on 1 October 2019. We used placeholder text in 99 private repositories across four local Gitea 28.4.0 organizations~\cite{gitea}. Each worker could read all but one repository in its organization and subscribed to all of these. The gateway used the organization feed~\cite{hooks} and a four-slot page.

An issue takes its rank when the gateway receives its webhook. It becomes searchable later, when its batch commits to SQLite. We used this gap to build two schedules. The private batch commits just before the read in one and just after it in the other, but always before the next poll. Readable batches always commit before the read. Each paired replay starts from the same history, with all previous batches committed before their respective reads. Only the current private batch is delayed in the second schedule, so no private record enters the index between the two reads. The worker receives poll numbers and cumulative counts from readable repositories only, and no global completion signal.

\subsection{Can the worker tell which schedule ran?}

We compare three tests, each using more information than the last.
\begin{itemize}
\item \textbf{Drop} uses only the list lengths.
\item \textbf{Count} adds the sizes of the readable batches.
\item \textbf{Slots} adds the positions of readable messages in an anonymous receipt stream and a bit indicating any organizational activity.
\end{itemize}
A detection means that in every consistent history, a private record entered the index between two reads. The worker does not know the commit schedule, so all tests also allow for earlier late commits.

We selected 87 worker--poll pairs in archive order with both kinds of arrival, matching tasks and enough receipt information for Slots to succeed. We replayed them in three serial deliveries and one concurrent delivery, verified signatures and retained each body, all 20 headers, routes and receipt times. In each run, delaying the commit changed all 87 lists, while assignments, notifications and acknowledgements stayed identical.

\begin{table}[t]
\centering\small
\caption{Four deliveries of the same 87 selected cases. The first two columns count pairs of issues whose order differs from the gateway's. The last three count cases where the worker could establish private entry into the index.}
\label{tab:hooks}
\begin{tabular*}{\linewidth}{@{\extracolsep{\fill}}lrrrrr@{}}
\toprule
&\multicolumn{2}{c}{Order differences}&\multicolumn{3}{c}{Cases detected}\\
\cmidrule(lr){2-3}\cmidrule(l){4-6}
Run & Archive & Repository feed & Drop & Count & Slots\\
\midrule
Serial 1 & 0 & 0 & 84 & 84 & 87\\
Serial 2 & 3 & 0 & 84 & 84 & 87\\
Serial 3 & 8 & 1 & 84 & 84 & 87\\
Concurrent & 64 & 4 & 82 & 82 & 84\\
\bottomrule
\end{tabular*}
\end{table}

List lengths alone were enough in most cases (Table~\ref{tab:hooks}). Drop detected the same 82 of the 87 cases in every run, and Count gave the same totals as Drop. Slots resolved all 87 in serial delivery and 84 in concurrent delivery.

We then repeated the same hours on 8 and 15 October with the same grants, an empty initial index and every poll with both kinds of arrival. Count detected private activity in 25 of 31 and 13 of 27 cases, respectively. Assignments, notifications and acknowledgements again matched across schedules.

\subsection{What must the worker know?}

The worker need not know the exact page limit. Count gave the same results when the worker knew only that the limit was constant and equal to three, four or five. What matters is that the limit stays the same between polls. One that could change at every poll would account for all Count detections. Delaying the commit and shrinking the page from four to three reproduced even the ordered list in 79 of the 82 common cases in every run.

The list tells the worker when a record entered the index, which can be later than its creation. When we delayed private indexing by one poll, 122 of 141 list decreases occurred in intervals when nobody had opened a new private issue. In every case someone had opened one during the current or preceding interval.

\section{Counting Private Arrivals from Successive Lists}
\label{sec:audit}

A long bulletin can use up a worker's token budget and push several old bulletins off the list. A shorter list could now reflect either the budget or a private arrival. To separate them, the worker asks whether the next missing bulletin would have fit. We apply this test to one list, then to a whole sequence, and finally ask when two lists are enough.

We consider fixed permissions and an index ordered by entry time, where each new batch goes at the front. The worker knows the order of all readable records and when each arrived relative to the polls. Appendix~\ref{app:checks} treats the receipt-ordered index of Section~\ref{sec:service}, where a late record keeps its older position.

\subsection{How many slots are private?}

At a fixed page limit $k$, compare the length received, $e_t=|E_t|$, with the length $q_t=|Q_t|$ the worker would receive from its own records. If there are $a_t$ readable records on the shared page, they are the newest $a_t$ readable records. Applying the same budget to both lists gives $e_t=\min(a_t,q_t)$.

\begin{lemma}[Page occupancy]\label{lem:occupancy}
If $e_t<q_t$, exactly $k-e_t$ slots on the shared page hold private records.
\end{lemma}
\begin{proof}
A page with a vacant slot would contain every readable record and give $e_t=q_t$. Hence the page is full. Since $e_t=\min(a_t,q_t)<q_t$, exactly $e_t$ of its records are readable.
\end{proof}

In Fig.~\ref{fig:handoff-boundary}, the worker has room for $[c,b,a]$ but sees only $[c,b]$. One slot must be private. To date that record, we need to know how long it could have occupied the slot.

\subsection{Reading the boundary of a list}

Suppose the limit at poll $p_s$ can be any integer in $[L,K]$, independently at each poll. For a known fixed limit set $L=K=k$. Compute $q_s$ at the largest width $K$. Each received list must be the first $e_s\le q_s$ records of this reference. Reject any other list as inconsistent with the model.

Draw a timeline with one vertex for the initial poll $p_0$, each readable arrival and each later poll through $p_t$. At each vertex $v$, let $H_v$ count all private arrivals so far. These integers start at zero and never decrease. At poll $p_s$, let $v_r$ denote the $r$th newest readable record. Each private arrival since $v_r$ adds one to its position on the shared list. Its rank is therefore
\[
 R_s(r)=r+H_{p_s}-H_{v_r}.
\]
Only two records matter. The last record received must rank at most $K$. The first missing record, if it fits the budget, must have rank greater than $L$. Rewriting these tests gives
\begin{align}
 H_{p_s}-H_{v_{e_s}} &\le K-e_s &&\text{if } e_s>0,\label{eq:in}\\
 H_{v_{e_s+1}}-H_{p_s} &\le e_s-L &&\text{if } e_s<q_s.\label{eq:out}
\end{align}
For $[c,b]$ at width three, seeing $b$ allows at most one private arrival after $b$. Missing $a$ requires at least one after $a$. If the worker cannot tell whether $a$ fits, it can omit~\eqref{eq:out} and still obtain a valid lower bound.

\begin{lemma}[Compatible histories]\label{lem:compatible}
After the prefix check, a sequence of nondecreasing integer counts starting at zero can produce all the observed lists if and only if it satisfies~\eqref{eq:in} and~\eqref{eq:out} at every poll.
\end{lemma}
\begin{proof}
The rank tests prove necessity. For sufficiency, insert $H_v-H_u$ private records between each pair of consecutive vertices $u,v$. At poll $p_s$ take the smallest allowed page that includes the last delivered record, $k_s=\max\{L,R_s(e_s)\}$, with $R_s(0)=0$. By~\eqref{eq:in}, $k_s\le K$.

If $e_s<q_s$, the next record ranks beyond $L$ by~\eqref{eq:out} and beyond $R_s(e_s)$ by order. It therefore misses the chosen page. If $e_s=q_s$, the budget, the maximum width or the end of the list prevents any further delivery. The same inserted records work for every poll.
\end{proof}

\subsection{How many arrivals must have occurred?}

The smallest count compatible with these constraints is a shortest-path distance. Each inequality $H_v-H_u\le w$ gives an edge $u\to v$ of weight $w$ in a graph $G_t$. Add a zero-weight edge from each vertex to its predecessor to enforce monotonicity. Adding inequalities along a path bounds the difference between its endpoints. A negative cycle signals an impossible history. Otherwise write $d_t$ for shortest-path distance~\cite{temporal}.

\begin{theorem}[Private arrivals]\label{th:audit}
Given the readable history and an attainable sequence of lists through poll $t$, the minimum number of private arrivals after poll $i$ through poll $j$ is
\[
 \underline N(i,j\mid\mathcal T_t)=-d_t(p_j,p_i),\qquad 0\le i<j\le t.
\]
\end{theorem}
\begin{proof}
Follow predecessor edges back from $p_j$ to $p_i$. This direction bounds $H_{p_i}-H_{p_j}$ from above, so negating the shortest distance bounds the arrival count from below.

To attain the bound, assign $H_v=d_t(p_j,v)$ to every vertex reachable from $p_j$. The triangle inequality enforces every edge among these vertices. Since $d_t(p_j,p_j)=0$, the desired difference holds with equality.

Some later vertices may be unreachable. Start with any feasible integer labels on them and add the same large integer to each. This preserves all differences within the group. It also satisfies every edge entering the reachable set by raising its source label. No edge leaves that set. Finally subtract $H_{p_0}$ from all labels. Lemma~\ref{lem:compatible} turns the resulting counts into a history.
\end{proof}

With $n$ readable arrivals the graph has $n+t+1$ vertices and at most $n+3t$ edges. One Bellman--Ford run from $p_j$ handles every start time in $O((n+t)^2)$ time and linear space.

\subsection{Accounting for what the worker already knows}
\label{sec:side}

Notifications can narrow the possible histories. Suppose a timeline shows $c$ anonymous events between consecutive vertices $u,v$. Each event can independently be a private arrival or belong to another organization. Add $H_v-H_u\le c$. If an organization reports no activity, it can have no arrivals of either kind. If it reports activity and no readable record arrived, require at least one private arrival. A readable arrival also explains such a report.

\begin{corollary}[Prior evidence]\label{cor:prior}
Theorem~\ref{th:audit} remains exact with these constraints. If the current interval minimum rises from zero to a positive number when the worker adds the current list, the list establishes activity that the timeline, reports, readable history and previous lists left uncertain.
\end{corollary}
\begin{proof}
In each gap assign the required number of anonymous events to the private source and the rest elsewhere. The added constraints ensure enough events and enforce the activity reports. Lemma~\ref{lem:compatible} then realizes the lists. Conversely, every history must satisfy these constraints.
\end{proof}

Here the timeline records entries into the index. Section~\ref{sec:service} handles notifications that can precede entry. To claim a disclosure beyond the task log, we must also preserve the current assignments in a history with no private arrival. With just one slot, for instance, an empty log despite a new affordable bulletin can itself give away a private arrival.

\subsection{What two lists can tell us}
\label{sec:two}

Keep the readable history but set aside notifications and all except two lists. Let $y,e$ be their lengths and $n$ the number of readable arrivals between them. Write $q$ for the reference length at the second poll and $[z]_+=\max(0,z)$. If $e-n\le y$, the exact minimum is
\[
 m_2=\begin{cases}
 0 & e=q,\\
 [L-e]_+ & e<q,\ n>e,\\
 [y-e-(K-L)]_+ & e<q,\ n\le e.
 \end{cases}
\]
At fixed width an old record that still fits must have fit before, so $e-n\le y$. If a wider page violates this condition, use Theorem~\ref{th:audit} with just the two lists.

In the first case nothing is missing. In the second, private arrivals must have pushed a new record past the smallest page. In the third, the list shrank by more than a narrower page can explain. At fixed width this gives $y-e$, as in Lemma~\ref{lem:drop}. Appendix~\ref{app:two} gives the proof.
\subsection{When can the whole sequence tell us more?}
\label{sec:partition}

Suppose the worker tries every way of dividing a month into intervals. For each division it adds the counts guaranteed by the two lists at each interval's endpoints. Can even the best division miss something?

Consider $m+1$ lists numbered $0,\ldots,m$ with fixed width and budget. Keep the readable history, leave earlier private activity unrestricted and use no other signals. Let $m_{ij}$ be the minimum from lists $i,j$ alone. The best sum over all partitions satisfies $D_0=0$ and $D_j=\max_{i<j}(D_i+m_{ij})$. Let $J$ be the minimum consistent with all the lists.

\begin{theorem}[Partition threshold]\label{th:partition}
The two methods agree on the presence of activity. That is, $D_m>0$ if and only if $J>0$. They also agree on the count for $m\le4$. With five intervals, $J$ can exceed $D_m$.
\end{theorem}
To learn only whether activity occurred, an auditor can thus compare lists in pairs.
\begin{proof}
The distinction is that a surviving record can give an upper bound on arrivals. We show where such a bound can help.

Let $A_i$ count readable arrivals through poll $i$, $b_i=A_i-e_i$ and $c_i=k-e_i$. Write $a_r$ for the $r$th readable arrival in chronological order. An omitted record cannot reappear when new records are added at the front, so $b_i$ never decreases.

Reduce the graph to poll vertices. For every $i<h$ add a backward edge $h\to i$ of weight $-m_{ih}$. For $i<j$ with $b_j<A_i$, add a forward edge $i\to j$ of weight $c_j$. The backward edge follows from Theorem~\ref{th:audit} using just the endpoint lists. The forward edge follows by stepping back to $a_{b_j+1}$, the oldest record still visible at $j$, and using~\eqref{eq:in}.

These edges preserve the distance from $m$ to $0$. To see this, split an original shortest path at every poll it visits. A backward piece uses only its endpoints' constraints and cannot beat the corresponding backward edge. A forward piece must end through $a_{b_j+1}$. Starting with~\eqref{eq:out} would reach $a_{b_i}$, too early because $b_i\le b_j$. It must therefore step back at zero cost and pay $c_j$.

Backward-only paths give $-D_m$. All paths together give shortest distance $-J$. A negative path must use a negative backward edge. Its interval can be part of a partition, which proves agreement on the presence of activity.

Choose a shortest path with the fewest edges. It visits no vertex twice. Suppose $i\to j$ is its first forward edge, preceded by $h\to i$. If $h>j$, the two-list formula gives $m_{ih}\le m_{jh}+c_j$. Indeed, if $e_h<q_h$, then $m_{ih}\le c_h$ and $m_{jh}\ge[c_h-c_j]_+$. Otherwise both minima vanish. Taking $h\to j$ directly would cost no more and save an edge.

Hence $0<i<h<j<m$. The next vertex after $j$ cannot be $0$ either. Since $c_j-m_{0j}\ge0$, the direct edge $i\to0$ would do at least as well. A forward step thus needs four distinct interior polls, which requires at least five intervals.

For a matching example take $k=B=4$ and unit costs. Start with $[a]$. The next five readable batches in arrival order are $(b,c),\varnothing,(d),(e),\varnothing$. The six lists are
\[
 [a]\quad[c,b,a]\quad[c,b]\quad[d,c]\quad[e,d,c]\quad[e].
\]
The recurrence gives $(D_0,\ldots,D_5)=(0,0,1,2,2,4)$. Let $N_{ij}$ count private arrivals in $(i,j]$. Record $c$ survives through poll four alongside $d,e$, leaving room for at most one private arrival since poll one. Subtracting this upper bound on the overlap lets us combine lower bounds from different intervals,
\[
 N_{05}=N_{25}+N_{12}-N_{14}+N_{34}+N_{03}
 \ \ge\ 3+1-1+0+2=5.
\]
These lists arise with one private arrival between $b$ and $c$, one in interval two and three in interval five.
\end{proof}

\section{How Much History Does the Worker Need?}
\label{sec:design}\label{sec:measure}

For a single week, the last two lists told the worker almost as much as the entire history. Over four weeks, a worker that need not date each arrival could establish 2.85 times as many.

We replayed the 2,294 resolved issues in the SWE-bench test split~\cite{swe,dataset} in creation order, breaking ties by instance ID. We kept every week from 10 August 2012 through 15 August 2023, including empty weeks and the last partial week. We tried all 924 ways to grant read access to six of twelve repositories. A grant--week is one week's observation under one grant. Grants give overlapping views of one trace.

Each page held up to 30 issues~\cite{github}. We charged four framing units per issue plus its problem statement's token count (\code{cl100k\_base}, tiktoken 0.14.0). We report the 8,192-unit budget below and compare it with 2,048 in Appendix~\ref{app:checks}.

\subsection{Did a private issue arrive this week?}

A private issue from last week can still occupy a slot. Treating every list shorter than $Q$ as evidence of a new private issue therefore gave false alarms in 11.19\% of grant--weeks with no private arrivals. The bound of Theorem~\ref{th:audit} was zero in all of them.

Both readable and private issues arrived in 212,414 grant--weeks. Withholding that week's private arrivals changed 97,451 lists. The worker sees only the original list, so it must also rule out an older issue as the explanation. With the full history, it could do so in 45,619 grant--weeks. The last two lists alone gave 45,209, or 99\% of these detections.

The bound also covers an uncertain page limit. When the limit could take any value from 29 to 31 at each poll, the full history established activity in 10,263 grant--weeks.

\subsection{Did a private issue arrive at any point in four weeks?}
We split the first 572 weeks into disjoint four-week blocks. At the end of each block we used the same observations to compute a minimum for each week and a minimum for the whole block. In 3,416 grant--block pairs all four weekly minima were zero, yet at least one private arrival was certain. As in the bulletin example, different histories placed that arrival in different weeks.

\begin{figure}[!htb]
\centering
\includegraphics[width=\linewidth]{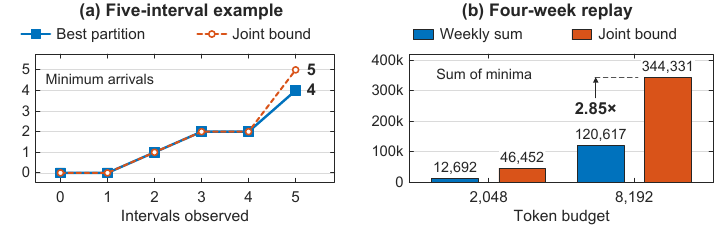}
\Description{In the five-interval example the joint count reaches five while the best partition gives four. At 8,192 units in the replay, the four-week minima sum to 344,331 and the weekly minima to 120,617.}
\caption{Two comparisons. (a) With the same five intervals, combining all lists can beat the best partition. (b) With the same history, counting arrivals over four weeks can establish more than requiring each arrival to be dated to a week.}
\label{fig:four}
\end{figure}

The four-week minima totaled 344,331, or 2.85 times the sum of weekly minima (120,617). Both use the full history. The gain comes from not having to date each arrival.

With just the five lists bounding four weeks, the best partition and joint inference both gave 334,108, as Theorem~\ref{th:partition} predicts. Earlier lists raised this to 344,331 (Table~\ref{tab:four}). The two methods also tied on five-week windows. Over eight weeks, joint inference gave a higher count in 83 of 65,604 grant--block pairs. The best partition is thus nearly exact on this trace.

\section{Sending the Right Tasks Without Revealing Activity}
\label{sec:analysis}

A worker that needs full context should receive $Q$. For independent tasks, the gateway can use just the new records under two conditions. Older records must never affect the selection of new ones. Adding records must never make an older one newly qualify.

Let $U$ be the new readable records and $V$ the older ones, newest first. A deterministic rule $F$ selects whole records in order using fixed public parameters. Write $Y|_U$ for the records of $Y$ whose IDs occur in $U$.

\begin{proposition}[Exact incremental release]\label{th:jobs}
Selecting from each new batch alone gives the same ordered first appearances as selecting from the full readable history on every stream if and only if, for all disjoint $U,V$,
\begin{align}
 F(U\cat V)|_U &= F(U),\label{eq:fresh}\\
 \mathcal I(F(U\cat V)|_V)&\subseteq\mathcal I(F(V)).\label{eq:old}
\end{align}
\end{proposition}
\begin{proof}
Consider two polls, first with $V$ alone and then with $U$ in front of $V$. Every selected record from $U$ is new, so matching the assignments requires~\eqref{eq:fresh}. If a record from $V$ first appeared at the second poll, the gateway reading only $U$ would miss it. This proves~\eqref{eq:old}.

Conversely, take $V$ to be the entire previous readable history. By~\eqref{eq:old} every selected old record appeared at the preceding poll. Removing those repeats leaves exactly $F(U)$ by~\eqref{eq:fresh}.
\end{proof}

The prefix rule $F=T_B L_k$ satisfies both conditions. Older records cannot change where selection stops among new ones. New records consume space, so they cannot make an older record fit. For fixed grants, limits and additive costs, let $N_t$ be the new batch in $X_t=N_t\cat X_{t-1}$. The gateway can send
\begin{equation}
 W_t=T_B L_k P_A N_t=J_t(Q).\label{eq:release}
\end{equation}
Identical readable histories give identical readable batches at every poll. Thus $W$ protects activity and preserves the task log.

\begin{figure}[!htb]
\centering
\includegraphics[width=\linewidth]{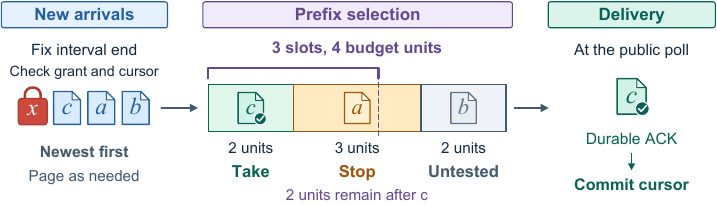}
\Description{The gateway removes private record x before selection. It sends c and stops at a because a costs more than the two units left. It advances its cursor after acknowledgement.}
\caption{Selecting new tasks at the gateway. With three slots and four budget units, $c$ uses two units. The gateway stops at $a$, even though $b$ would fit.}
\label{fig:gate}
\end{figure}

Skipping records that do not fit breaks~\eqref{eq:old}. In Fig.~\ref{fig:gate}, the first batch $[a,b]$ leaves room only for $a$. Then $c$ arrives. A gateway scanning $[c,a,b]$ can take $c$, skip $a$ and send $b$ for the first time. A gateway reading just $[c]$ misses $b$. With this rule, processing only new records missed 1,853 weekly assignments at 8,192 units and 17,603 at 2,048.

\subsubsection{When both policies assign the same tasks.}

If each batch contains at most $k$ records in total, the shared page contains every new record. Both $E$ and $Q$ select the same new tasks. Any older record in $E_t$ also appears in $Q_t$. Applying~\eqref{eq:old} repeatedly shows that it qualified when it arrived and hence appeared under $E$ then. Thus $J_t(E)=J_t(Q)$, even if the lists differ.

The busiest week had 18 arrivals for 30 slots. This explains why the weekly task logs matched for every grant in Section~\ref{sec:measure}. Over 28 days, private records could push a new readable issue off the page. At 8,192 units $E$ missed 43,573 of 865,322 tasks, or 5\%. On a 90-day schedule it missed 89,192 of 425,221, or 21\%. With a complete change feed, $W$ missed none at either budget on 7-, 28- and 90-day schedules.

\section{Related Work}
\label{sec:related}

Shared resources can carry information across access boundaries~\cite{lampson}. B\"uttcher and Clarke~\cite{buettcher} ask whether search results agree with the user's accessible collection. Shared relevance statistics~\cite{wang} and limits applied before filtering~\cite{azure} can both break that agreement. Studies of outsourced databases show that answer size alone can be informative~\cite{volume}. We ask when omissions prove a private arrival, and in which interval.

An output can depend on a secret without telling the observer what happened~\cite{cuppens1994inference,biskup2002confidentiality}. Simulatable auditing asks what a query denial adds to earlier answers~\cite{simulatable}. Gradual release tracks changes in an observer's knowledge~\cite{gradual}. We compare two views of one handoff. Changing a reply and replaying the task tests noninterference~\cite{ifc}. Asking whether the worker can rule out silence tests predicate opacity~\cite{opacity}. Following Namiki et al.~\cite{namiki2025evaluation}, we keep the evaluator's evidence separate from the worker's.

Database views~\cite{denning}, Qapla~\cite{qapla} and Blockaid~\cite{blockaid} control what queries may disclose. Similar checks protect model inputs~\cite{perm}, shared memory~\cite{memory} and retrieval~\cite{afr}. Trimming context at the worker~\cite{trim} cannot undo an inference already possible at receipt. For continuous top-$k$ queries~\cite{topk}, Proposition~\ref{th:jobs} identifies when a change feed~\cite{graph} preserves first assignments.

Barth et al.~\cite{barth2011open} measure exposure between public patches and releases. We measure how early a worker can learn of coordination, relative to recorded public knowledge.

\section{What to Check in a Deployment}

First, check who receives the original list. In CloudBlue's Zapier workflow, managers see their unit's orders while a connected account reads a separate table~\cite{cloudorders}. Ask who controls that account. A digest may exclude private incidents~\cite{fire} even when its inputs reveal them. One ServiceNow page even announced 50 removed rows~\cite{snowreport}.

Second, replay the delivery rule as well as the query. A reply on a quiet day can become apparent at the next assignment (Section~\ref{sec:trigger}). To reproduce the worker's view, compare each delivered list with the last one the worker actually received.

Third, check where the limit applies. Limiting first keeps this check small. On a local in-memory SpiceDB 1.58.0 instance, checking four candidates (two readable) with \code{CheckBulkPermissions} took a median 0.27 ms, while streaming all 1,024 readable IDs with \code{LookupResources} took 27.83 ms. We verified fully consistent calls with direct viewer relations in 100 randomized rounds after ten warmups. A gateway can also build $Q$ by checking access in the index or fetching pages until the readable page is full.

\section{Conclusion}
\label{sec:conclusion}

A list that contains only authorized records can still prove that private activity took place. In our replay, lists still revealed vendor replies on 53\% of eligible days after a year of matching audits, and sending lists only with new tasks preserved 87\% of the detections. Our bounds show exactly what a sequence of lists proves and when two lists are enough. Audits should therefore cover what reaches the worker before deduplication. For full context, a service should check permissions before applying the limit. For independent tasks, it can send only new records under the conditions of Proposition~\ref{th:jobs}.

\begin{credits}
\subsubsection{Use of AI tools.}
Codex assisted with experimental design, implementation, analysis and drafting. Claude was used to polish the text.
\end{credits}

\label{bodyEnd}
\clearpage
\bibliographystyle{splncs04}
\bibliography{references}
\appendix
\section{Appendix: How We Checked the Results}
\label{app:checks}

\subsection{Which dates count as early?}

We linked responses to bulletins by archive directory, using \code{DateResponded} and \code{DateFirstPublished}. Public markers used the earlier of publication and \code{DatePublic}. They carried no reply IDs. Only the evaluator used other notes and NVD dates linked by CVE or legacy CAN identifiers. With these, 197 of 206 early detections remained.

\begin{table}[!htb]
\centering\small
\caption{Daily replay. Starting from the main result, we tighten date checks cumulatively (top) or extend the task audit (bottom). Eligible days precede all associated signals. Audit windows can overlap. Lead is the median in days among detections.}
\label{tab:dates}
\begin{tabular*}{\linewidth}{@{\extracolsep{\fill}}lrrr@{}}
\toprule
Audit condition & Eligible days & Detected & Lead\\
\midrule
Main replay &420&197&13\\
Complete NVD coverage for all cases &341&156&12\\
Creation $\le$ notification $\le$ reply &277&128&10.5\\
Public knowledge before bulletin &69&32&10.5\\
\midrule
Matching tasks for 7 days &338&168&13\\
Matching tasks for 30 days &262&134&12.5\\
Matching tasks for 365 days &130&69&12\\
\bottomrule
\end{tabular*}
\end{table}

The 197 dates covered 189 notes. On 45 dates the worker received new tasks. Triggering delivery with $J_t(Q)$ gave 159 eligible intervals and the same detection counts as Section~\ref{sec:trigger}. Requiring matching tasks at the first delivery too left 142 intervals under either trigger, with 98 daily and 86 endpoint detections.

Only one day can be partially represented on a page. Grouping each day's replies first or last thus gives the extreme readable counts. If yesterday's minimum exceeds today's maximum, every ordering gives a drop. When replies rank first, matching tasks on a mixed day also ensures that all new bulletins fit. This test retained 379 of the 418 detections, 180 of them early.

Limits of 10 and 30 gave 226 and 222 early detections. Delaying indexing by one or seven days after routing gave 172 or 113. Weekly polling gave 53 early intervals. We checked all daily lists, including runs withholding replies, against an independent full-history implementation.

\subsection{What ran locally?}

The desk ran SpiceDB 1.58.0, langchain-spicedb 0.2.0, langchain-core 1.9.5 and OpenAI Agents SDK 0.27.0. The gateway filtered the shared page with \code{SpiceDBAuthFilter} for $E$. For $Q$ it queried only readable records with \code{SpiceDBPreFilterRetriever}.

In n8n 2.50.16 (core and nodes-base 2.50.15), we ran the ServiceNow v1 node, grouping and scoring code, batch loop, limit and threshold. For one incident open 60 minutes, we supplied an empty response or 1, 4, 19 or 20 records, each lasting 60, 80 or 120 minutes. We fixed the clock, omitted the wait and rendered alerts locally. Eight tests triggered alerts. Empty history defaulted to 240 minutes.

\subsection{Reconstructing the notification experiment}

Of 99 workers, 92 had matching $E,Q$ task logs over all 48 polls in archive order. Removing private arrivals changed 91 of their 103 mixed lists. The Slots test identified 87 of those 91. The 82 cases detected by length in all four deliveries covered 65 repositories and 33 polls.

Count enumerates every possible history, starting from an empty index. At each poll it interleaves the readable arrivals with up to four private records in every order and commits the private batch before or after the read. It discards branches that contradict the observed length. It saves the four newest positions after both commits and flags nonempty late batches. A late record keeps its receipt rank. Always putting it first would raise the common count from 82 to 83.

Slots fixes the readable positions on the receipt timeline. It assigns each remaining position to the private source or elsewhere, requiring agreement with the organization's activity bit even beyond the page. Both tests establish entry only if every surviving branch has a late private batch from the previous poll or one committed before this read.

\subsection{Proof of the two-list formula}
\label{app:two}

Consider the first missing record in Section~\ref{sec:two}. If $e=q$, removing the interval's private arrivals and using width $K$ reproduces the second list. If $e<q$ and $n>e$, the first missing record is new. Pushing it past the smallest page requires at least $[L-e]_+$ private arrivals. Place that many directly ahead of it and choose width $\max(L,e)$.

Otherwise $u=e-n$ old records remain. The $n$ new readable records, $h$ new private records and a narrower page can displace at most $n+h+K-L$ old entries. Thus $h\ge y-e-(K-L)$.

For equality, use a previous page of width $K$. Put the newest $u$ readable records first, the other $y-u$ delivered records last and private records in between. Put older readable records beyond the page. Prepend $n+h$ arrivals with $h=m_2$ and choose width $w=\max(L,e)$. The remaining $w-n-h$ slots lie between $u$ and $K-(y-u)$, retaining exactly the desired $u$ readable records.

\subsection{Checking the bounds}

We enumerated up to three polls with 0--2 readable arrivals costing 1 or 3 and up to $K$ private arrivals each. Budgets were 2 and 4, widths 1--3 or ranges $[1,3]$, $[2,3]$. Across 34,147 groups sharing a readable history and lists, the graph matched all 198,266 minima, including 98,074 ending before the last poll. A second solver verified Table~\ref{tab:four} from worker inputs alone.

Of the 3,416 cases spanning 914 grants and 45 blocks, endpoints sufficed in 2,432. Intermediate lists resolved 398 more and 586 needed earlier lists. Earlier lists raised 627 block minima from zero to positive overall. At 8,192 units, 28,127 of 251,381 grant--weeks without private arrivals fell short of $Q$. At 2,048 units, withholding private arrivals changed 5,927 mixed lists. The worker detected 1,980, or 242 with limits in $[29,31]$. At this budget $E$ missed 0.6\% of tasks over 28 days and 2.5\% over 90 days.

\begin{table}[!htb]
\centering\small
\caption{Four-week blocks at width 30. Positive counts grant--block pairs with a nonzero minimum. Sum adds the minima over all pairs (1,055,670 private arrivals across grants).}
\label{tab:four}
\begin{tabular*}{\linewidth}{@{\extracolsep{\fill}}lrrrr@{}}
\toprule
&\multicolumn{2}{c}{2,048 units}&\multicolumn{2}{c}{8,192 units}\\
\cmidrule(lr){2-3}\cmidrule(l){4-5}
Evidence and objective & Positive & Sum & Positive & Sum\\
\midrule
Endpoints only &4,111&36,249&28,172&287,690\\
Five lists, $D_4$ or joint &7,912&45,968&42,010&334,108\\
Full history, weekly sum &7,378&12,692&39,221&120,617\\
Full history, joint &7,925&46,452&42,637&344,331\\
\bottomrule
\end{tabular*}
\end{table}

\end{document}